\documentclass[prx,reprint,aps,amsmath,amssymb,amsfonts,superscriptaddress,notitlepage,floatfix]{revtex4-2} 
\usepackage{pifont}
\usepackage[colorlinks=true,citecolor=blue,urlcolor=blue,linkcolor=blue,hyperfigures=true]{hyperref}
\usepackage{graphicx}
\usepackage{amsmath,amsfonts,amssymb}
\usepackage[table,x11names]{xcolor}
\usepackage{color}
\usepackage{changes}
\usepackage{booktabs}
\usepackage{ulem}
\usepackage[export]{adjustbox}

\usepackage{subcaption}
\usepackage{xspace}

\newcommand{\iwn}{i\omega_n}
\newcommand{\iwnp}{i\omega_{n'}}
\newcommand{\iwnpp}{i\omega_{n''}}
\newcommand{\iwm}{i\nu_m}

\newcommand{\kvec}{\mathbf{k}}

\newcommand{\qvec}{\mathbf{q}}

\newcommand{\knvec}{\vec{k}_n}
\newcommand{\knpvec}{\knvec'}
\newcommand{\knppvec}{\knvec''}
\newcommand{\qmvec}{\vec{q}_m}

\newcommand{\Gmat}{\mathbf{G}}
\newcommand{\Sigmamat}{\mathbf{\Sigma}}

\newcommand{\tauthree}{\mathbf{\tau}_3}

\begin{document}

\preprint{APS/123-QED}

\title{Quantifying the Relevance of Vertex Corrections for the Description of Layered Superconductors}

\author{Y. in 't Veld}
\affiliation{I. Institute of Theoretical Physics, Universit{\"a}t Hamburg, D-22607 Hamburg, Germany}
\author{M. I. Katsnelson}
\affiliation{Institute for Molecules and Materials, Radboud University, 6525 AJ Nijmegen, the Netherlands}
\affiliation{Wallenberg Initiative Materials Science for Sustainability, Uppsala University, 75121 Uppsala, Sweden}
\author{M. R\"osner}
\email[Corresponding author, ]{malte.roesner@uni-bielefeld.de}
\affiliation{Faculty of Physics, Bielefeld University, 33501 Bielefeld, Germany}
\author{A. J. Millis}
\affiliation{Center for Computational Quantum Physics, Flatiron Institute, New York, NY 10010, United States of America}
\affiliation{Department of Physics, Columbia University, New York, NY 10027, United States of America}

\date{\today}

\begin{abstract}

Eliashberg theory for conventional superconductors relies on Migdal's theorem, which justifies neglecting vertex corrections in three-dimensional systems when the relevant phonon frequencies are much smaller than the Fermi energy. Here, we study the limits of Migdal's theorem for two-dimensional superconductors in the presence of both, local electron-phonon and Coulomb interactions. To this end, we introduce a formalism based on a perturbative expansion around the leading eigenvalue of the linearized one-loop gap equation. In this way, we avoid an uncontrolled summation of additional diagrams within the self-consistency loop and we are able to disentangle contributions from different diagrams to the superconducting state. We find that Migdal's theorem remains valid for two-dimensional phonon-mediated superconductors, but it can break down when the local Coulomb interaction becomes too large. Our results furthermore show that the electron-phonon and Coulomb interactions interplay in non-trivial ways in the evaluation of vertex corrections and highlight the potentially misleading interpretation of the effects of a simplified Tolmachev-Morel-Anderson pseudopotential $\mu^*$ to treat the effects of Coulomb repulsions in two-dimensional superconductors.
  
\end{abstract}

\maketitle

\section{Introduction}

Eliashberg theory is widely applied to evaluate superconducting critical temperatures $T_c$ \cite{eliashberg_interactions_1960,eliashberg_temperature_1960,marsiglio_eliashberg_1992,cai_superconductivity_2026,schrieffer,vonsovsky}.
The theory is based on a one-loop approximation for the electron self-energy in interacting electron-phonon systems with vertex corrections being neglected.
This approximation is justified by Migdal's theorem, which states that vertex corrections are proportional to $\omega_e / E_F$ in three-dimensional (3D) systems, with $\omega_e$ being a representative phonon frequency and $E_F$ the Fermi energy \cite{migdal_interaction_1958}.

However, even in 3D systems the limit of applicability of Migdal's theorem, for example as a function of the electron-phonon coupling, is not exactly known \cite{bauer_quantitative_2011,esterlis_breakdown_2018,schrodi_full-bandwidth_2020}.
This has motivated various works to propose theories beyond Eliashberg theory, for example by systematically including higher-order self-energy diagrams \cite{grimaldi_nonadiabatic_1995-1,pietronero_nonadiabatic_1995,grimaldi_nonadiabatic_1995,cappelluti_nonadiabatic_1996,sano_effect_2016} or by deriving algorithms that find the exact self-energy in certain limits \cite{takada_exact_1995,takada_vertex_1995,liu_towards_2021,huang_theoretical_2023}.
Other works have instead focused on corrections to the interaction, for instance by including vertex corrections in the form of the Kukkonen-Overhauser ansatz \cite{wang_origin_2023,cai_superconductivity_2022,pellegrini_ab_2023} or by incorporating the renormalization of phononic properties by the electrons \cite{schrodi_influence_2021}.

With the advent of layered materials in the form of atomically thin elemental superconductors or van der Waals superconductors, Eliashberg theory has frequently been applied to low-dimensional materials as well~\cite{pellegrini_eliashberg_2022,aperis_multiband_2018}, even though the applicability of Migdal's theorem is not formally guaranteed in this case \cite{migdal_interaction_1958,madhukar_coupled_1977}.
While several works have investigated the effect of vertex corrections on low-dimensional phonon-mediated superconductors \cite{nicol_vertex_1994,bauer_quantitative_2011,esterlis_breakdown_2018,schrodi_full-bandwidth_2020,zhang_applicability_2024}, the effect of the Coulomb interaction in two-dimensions (2D), which can be particularly strong due to the relatively weak screening compared to 3D bulk materials, is relatively unexplored in this context. 
A common way to study the importance of vertex corrections is by including higher-order diagrams in the superconducting gap equation~\cite{grimaldi_nonadiabatic_1995-1,pietronero_nonadiabatic_1995,grimaldi_nonadiabatic_1995,cappelluti_nonadiabatic_1996,sano_effect_2016,secchi_phonon-mediated_2020}. However, this approach may be unreliable, because the additional diagrams can be partially canceled by neglected higher-order diagrams. As a result, the missing cancellations can compound at each self-consistency iteration, such that it is not guaranteed that the converged solution is a physical one.

In order to address these problems, we propose here a formalism that starts from the converged solution of a linearized one-loop superconductivity theory, and subsequently applies perturbation theory around the leading eigenvalue of the gap equation. 
In this way, we obtain an estimate for the magnitude of vertex corrections while avoiding their treatment within the self-consistency loop. 
Moreover, since the formalism is based on a linearized gap equation, it can be used for temperatures above the critical temperature. The perturbative nature further avoids the computationally expensive diagonalization of the vertex-corrected superconducting kernel and allows to disentangle the contributions of different diagrams, yielding an overall better understanding of the origin of the breakdown of one-loop theories.

After deriving the formalism, we will present results for a 2D phonon-mediated superconductor with and without a local Coulomb repulsion term, which will serve as a proof of concept for the method.

\section{Second-Order Diagrams}

In order to systematically investigate second-order corrections beyond the one-loop approximation, we define a Dyson perturbation series that starts from a reference solution of the one-loop Eliashberg gap equation.
We define the reference one-loop self-energy in the Nambu-Gor'kov basis as
\begin{equation}
    \Sigmamat^{(\text{ref})}(\knvec) =
        \begin{pmatrix} 
            0 & \phi^{(1)}(\knvec) \\
            \phi^{(1),*}(\knvec) & 0
        \end{pmatrix},
\end{equation}
where we introduce respective fermionic and bosonic four-vectors as
\begin{equation}
    \knvec = (\kvec,\iwn)
    \quad \text{and} \quad
    \qmvec = (\qvec,\iwm),
    \label{eq:fourVectorShorthand}
\end{equation}
where $\iwn$ and $\iwm$ are fermionic and bosonic Matsubara frequencies, and $\kvec$ and $\qvec$ are wave vectors running over the Brillouin zone.
$\phi^{(1)}(\knvec)$ is the anomalous self-energy in the one-loop approximation, given by
\begin{equation}
    \phi^{(1)}(\knvec) = \frac{1}{\beta} \sum_{\knpvec} V(\knvec-\knpvec) F^{(1)}(\knpvec),
    \label{eq:phi1}
\end{equation}
with $V(\qmvec)$ the pairing interaction and $F^{(1)}(\knvec)$ the anomalous one-loop propagator. $\beta=T^{-1}$ is the inverse temperature. 
The reference Green's function $\Gmat^{(\text{ref})}(\knvec)$ is given by the usual Dyson equation
\begin{align}
    \Gmat^{(\text{ref})}(\knvec) &=
    \Gmat^{(0)}(\knvec) + \Gmat^{(0)}(\knvec) \Sigmamat^{(\text{ref})}(\knvec) \Gmat^{(\text{ref})}(\knvec) \nonumber\\
                                     &=
    \begin{pmatrix}
        G^{(0)}(\knvec) & F^{(1)}(\knvec) \\
        F^{(1),\dagger}(\knvec) & -G^{(0)}(-\knvec)
    \end{pmatrix},
\end{align}
with the bare Green's function $\Gmat^{(0)}(\knvec) = \text{diag}(G^{(0)}(\knvec), -G^{(0)}(-\knvec))$.
We linearize all expressions in the anomalous self-energy $\phi^{(1)}$, which yields after inverting the Dyson equation
\begin{equation}
    F^{(1)}(\knvec) = - G^{(0)}(\knvec) \phi^{(1)}(\knvec) G^{(0)}(-\knvec).
    \label{eq:F1}
\end{equation}
Substituting this expression into Eq.~\ref{eq:phi1} gives the self-consistent gap equation, which is solved to obtain $\phi^{(1)}(\knvec)$ and the critical temperature.
Note that we did not include the normal-state exchange contribution
\begin{equation}
    \Sigmamat^{\text{x}}(\knvec) =
        \begin{pmatrix} 
            \Sigma^{(1)}(\knvec) & 0 \\
            0 & -\Sigma^{(1)}(-\knvec)
        \end{pmatrix}
\end{equation}
in the reference self-energy, where $\Sigma^{(1)}(\knvec) = -\beta^{-1}\sum_{\knpvec} V(\knvec-\knpvec) G^{(0)}(\knpvec)$. It will be introduced in the following.

Corrections beyond the reference self-energy are treated in a procedure reminiscent of what is done for the polarization in the constrained random phase approximation (cRPA) \cite{aryasetiawan_frequency-dependent_2004}. The exact dressed Green's function can be written as
\begin{align}
    \Gmat(\knvec) &= \Gmat^{(0)}(\knvec) + \Gmat^{(0)}(\knvec) \Sigmamat(\knvec) \Gmat(\knvec) \nonumber\\
    &= \Gmat^{(\text{ref})}(\knvec) + \Gmat^{(\text{ref})}(\knvec) \Delta \Sigmamat(\knvec) \Gmat(\knvec),
\end{align}
where $\Sigmamat(\knvec)$ is the exact self-energy and $\Delta \Sigmamat(\knvec) = \Sigmamat(\knvec) - \Sigmamat^{(\text{ref})}(\knvec)$ contains all self-energy contributions that are beyond the one-loop approximation.
\begin{figure}[t!]
    \centering
    \begin{subfigure}[b]{0.49\textwidth}
        \includegraphics[scale=1]{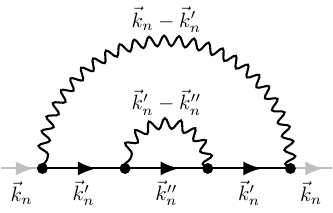}
    \end{subfigure}
    \hfill
    \begin{subfigure}[b]{0.49\textwidth}
        \includegraphics[scale=1]{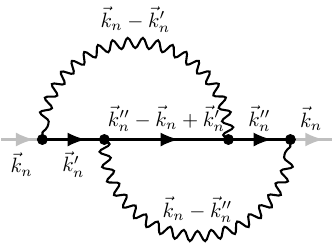}
    \end{subfigure}
    \caption{\label{fig:SESecondOrder} Second-order self-energy diagrams. The solid lines are reference electron propagators in the Nambu-Gor'kov space $\Gmat^{(\text{ref})}$, the wavy lines are the electron-electron interactions $V$ and the dots are bare $\tauthree$ vertices. Gray Green's function lines are considered amputated.}
\end{figure}
Since we are interested here in the lowest order vertex corrections to the self-energy, we perform a diagrammatic expansion of $\Delta \Sigmamat(\knvec)$ and retain only contributions up to second order in the interaction strength $V$. 
In other words, we investigate corrections beyond Migdal's approximation to the electron self energy, {\em at fixed interaction}. This follows the spirit of contemporary ab initio Eliashberg calculations, which take the interaction as given and hold it fixed throughout the analysis of the superconducting properties. Vertex corrections to the interaction itself are formally of higher order in $V$ and involve physics beyond the scope of this work.
We find that $\Delta \Sigmamat(\knvec)$ is given by the sum of the exchange contribution $\Sigmamat^{\text{x}}(\knvec)$ and the diagrams shown in Fig.~\ref{fig:SESecondOrder}.
Note that the ``bare'' Green's function lines in these diagrams are given by the reference solution $\Gmat^{(\text{ref})}$ and not by $\Gmat^{(0)}$. The wavy lines indicate the fixed effective electron-electron interactions $V$.
As in Eliashberg theory, each bare vertex (indicated by black dots in Fig.~\ref{fig:SESecondOrder}) is accompanied by a $\tauthree$ Pauli matrix. By performing the matrix products in Nambu-Gor'kov space and subsequently linearizing, we find expressions for the normal and anomalous components of the self-energy corrections
\begin{equation}
    \Delta \Sigmamat(\knvec) \approx
        \Sigmamat^{\text{x}}(\knvec)
        +
        \begin{pmatrix} 
            \Sigma^{(2)}(\knvec) & \phi^{(2)}(\knvec) \\
            \phi^{(2),*}(\knvec) & -\Sigma^{(2)}(-\knvec)
        \end{pmatrix}.
\end{equation}
We are interested here in the effects of vertex corrections on superconductivity, such that we focus on the anomalous component $\phi^{(2)}(\knvec)$.
In terms of diagrams it is given by
\begin{align}
    \phi^{(2)}(\knvec) &=
    \includegraphics[scale=1,valign=c]{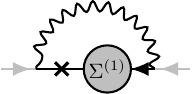}
    +
    \includegraphics[scale=1,valign=c]{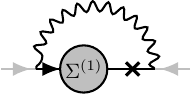} \nonumber\\
    &+
    \includegraphics[scale=1,valign=c]{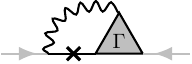}
    +
    \includegraphics[scale=1,valign=c]{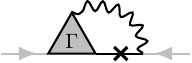} \nonumber\\
    &+
    \includegraphics[scale=1,valign=c]{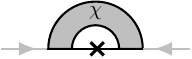},
\end{align}
where we denoted the normal and anomalous one-loop propagators ($G^{(0)}(\knvec)$ and $F^{(1)}(\knvec)$, respectively) as black lines with an arrow and a cross, respectively. The gray Green's function lines are considered amputated. Note that these diagrams are not in the Nambu-Gor'kov basis.
The corresponding mathematical expression is
\begin{widetext}
\begin{align}
    \phi^{(2)}(\knvec) =&
    \frac{1}{\beta} \sum_{\knpvec} V(\knvec-\knpvec) F^{(1)}(\knpvec)
     \left(
         G^{(0)}(\knpvec) \Sigma^{(1)}(\knpvec) + \Sigma^{(1)}(-\knpvec) G^{(0)}(-\knpvec)
    \right) \nonumber\\
    +& \frac{1}{\beta} \sum_{\knpvec} V(\knvec-\knpvec) F^{(1)}(\knpvec)
    \left(
        \Gamma(\knvec,\knpvec) + \Gamma(-\knvec,-\knpvec)
    \right) \nonumber\\
    -& \frac{1}{\beta} \sum_{\knpvec} F^{(1)}(\knpvec) \chi(\knvec,\knpvec).
    \label{eq:order2phi}
\end{align}
\end{widetext}
The first line captures the effect of normal-state renormalization to the superconducting state from the exchange self-energy.
\begin{figure}[t!]
    \centering
    \includegraphics[scale=1]{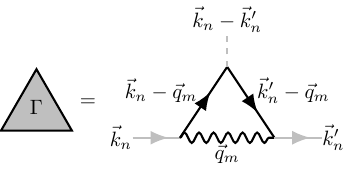}
    \caption{\label{fig:vertexGammaDiagram} The lowest-order three point vertex $\Gamma(\knvec,\knpvec)$. The solid lines are bare normal-state propagators $G^{(0)}$ and the wavy lines are the electron-electron interactions $V$. Gray lines are considered amputated.}
\end{figure}
The second line contains three-point vertex correction diagrams, with the lowest-order three-point vertex $\Gamma(\knvec,\knpvec)$ defined diagrammatically in Fig.~\ref{fig:vertexGammaDiagram} and given mathematically by
\begin{align}
    \Gamma(\knvec,\knpvec) &= -\frac{1}{\beta} \sum_{\qmvec} V(\qmvec) G^{(0)}(\knvec-\qmvec) G^{(0)}(\knpvec-\qmvec).
\end{align}
\begin{figure}[!]
    \centering
    \includegraphics[scale=1]{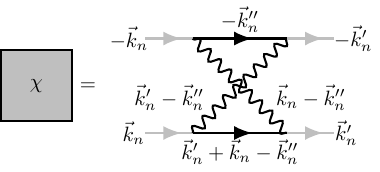}
    \caption{\label{fig:vertexChiDiagram} The four-point vertex $\chi(\knvec,\knpvec)$. The solid lines are bare normal-state propagators $G^{(0)}$ and the wavy lines are the electron-electron interactions $V$. Gray Green's function lines are considered amputated.}
\end{figure}
Finally, the third line is a four-point vertex correction term, where the four-point vertex $\chi(\knvec,\knpvec)$ is shown diagrammatically in Fig.~\ref{fig:vertexChiDiagram} and given by
\begin{align}
    \chi(\knvec,\knpvec) =& \frac{1}{\beta} \sum_{\knppvec} V(\knpvec-\knppvec) V(\knvec-\knppvec) \nonumber\\
    \times& G^{(0)}(\knpvec+\knvec-\knppvec) G^{(0)}(-\knppvec).
\end{align}

For completeness, the correction to the normal self-energy component is given by
\begin{align}
    \Sigma^{(2)}(\knvec) =&
    \includegraphics[scale=1,valign=c]{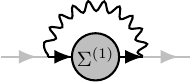}
    +
    \includegraphics[scale=1,valign=c]{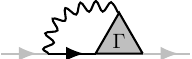} \nonumber\\
    =&-\frac{1}{\beta} \sum_{\knpvec}
    G^{(0)}(\knpvec) \Sigma^{(1)}(\knpvec) G^{(0)}(\knpvec) V(\knvec-\knpvec) \nonumber\\
     &-\frac{1}{\beta} \sum_{\knpvec} G^{(0)}(\knpvec) \Gamma(\knvec,\knpvec) V(\knvec-\knpvec),
    \label{eq:order2Sigma}
\end{align}
where the first term corresponds to the self-energy of the second cycle in the self-consistent exchange approximation and the second term is a three-point vertex correction term.

\section{The Perturbative Formalism}

In order to quantify the magnitude of the vertex corrections, we consider their effect on the leading eigenvalue of the linearized gap equation. To this end, we consider the linearized gap equation be written as an eigen problem
\begin{equation}
    \lambda \phi(\knvec) = \frac{1}{\beta} \sum_{\knpvec}  \hat{K}_{\knvec, \knpvec} \phi(\knpvec),
\end{equation}
where the leading eigenvalue $\lambda$ is defined such that $\lambda = 1$ at $T = T_c$.
In the one-loop approximation, the kernel is given by
\begin{equation}
    \hat{K}^{(1)}_{\knvec, \knpvec} = - V(\knvec-\knpvec) G^{(0)}(\knpvec) G^{(0)}(-\knpvec),
    \label{eq:K1}
\end{equation}
and correspondingly
\begin{equation}
    \lambda^{(1)} \phi^{(1)}(\knvec) = \frac{1}{\beta} \sum_{\knpvec}  \hat{K}^{(1)}_{\knvec, \knpvec} \phi^{(1)}(\knpvec).
\end{equation}
Using standard perturbation theory, we then perturb the one-loop kernel with contributions from vertex corrections $\hat{K}_{\knvec, \knpvec} \approx \hat{K}^{(1)}_{\knvec, \knpvec} + \hat{K}^{(2)}_{\knvec, \knpvec}$, such that the perturbed leading eigenvalue is given by
\begin{equation}
    \lambda^{(2)} = \lambda - \lambda^{(1)}
    \approx \frac{1}{\beta^2} \sum_{\knvec,\knpvec} \phi^{(1L)}(\knvec) \hat{K}^{(2)}_{\knvec, \knpvec} \phi^{(1)}(\knpvec),
\end{equation}
where $\phi^{(1L)}(\knvec)$ is the left eigenvector of the kernel $\hat{K}^{(1)}_{\knvec, \knpvec}$. The vertex corrected kernel $\hat{K}^{(2)}$ can be extracted from Eq.~\ref{eq:order2phi} by substituting the expression for $F^{(1)}$ and using the relation $\phi^{(2)}(\knvec) \approx \frac{1}{\beta} \sum_{\knpvec} \hat{K}^{(2)}_{\knvec, \knpvec} \phi^{(1)}(\knpvec)$.

To disentangle the effect of the various beyond-one-loop diagrams, we split the resulting eigenvalue corrections into three contributions $\lambda^{(2)} = \lambda^{(2\Sigma)} + \lambda^{(2\Gamma)} + \lambda^{(2\chi)}$, by also splitting the kernel $\hat{K}^{(2)} = \hat{K}^{(2\Sigma)} + \hat{K}^{(2\Gamma)} + \hat{K}^{(2\chi)}$. The $(2\Sigma)$ term is the exchange correction from the first line in Eq.~\ref{eq:order2phi}, with the kernel
\begin{align}
    \hat{K}^{(2\Sigma)}_{\knvec, \knvec} &=
     - V(\knvec-\knpvec) G^{(0)}(\knpvec) G^{(0)}(-\knpvec)\nonumber\\
                                         &\times \left (G^{(0)}(-\knpvec) \Sigma^{(1)}(-\knpvec) + \Sigma^{(1)}(\knpvec) G^{(0)}(\knpvec)\right).
\end{align}
The respective three- and four-point vertex correction kernels are given by
\begin{align}
    \hat{K}^{(2\Gamma)}_{\knvec, \knpvec} &=
        - V(\knvec-\knpvec) G^{(0)}(\knpvec) G^{(0)}(-\knpvec) \nonumber\\
        &\times \left( \Gamma(-\knvec,-\knpvec) + \Gamma(\knvec,\knpvec) \right)
\end{align}
and
\begin{equation}
    \hat{K}^{(2\chi)}_{\knvec, \knpvec} = G^{(0)}(\knpvec) G^{(0)}(-\knpvec) \chi(\knvec,\knpvec).
\end{equation}

\section{The Model}

We apply the formalism to a square-lattice model with nearest-neighbor hopping $t = 1.5$\,eV as well as local electron-phonon and Coulomb interactions. We set the chemical potential such that the electron density per spin $N \approx 0.26$ is around quarter filling and the Fermi energy with respect to the bottom of the band is $E_F = 4$\,eV. The corresponding Hamiltonian reads

\begin{align}
    H &= - t \sum_{\langle i,j \rangle \sigma} c^{\dagger}_{\sigma i} c^{\phantom{\dagger}}_{\sigma j} 
    + U \sum_{i} c^{\dagger}_{\uparrow i} c^{\dagger}_{\downarrow i} c^{\phantom{\dagger}}_{\downarrow i} c^{\phantom{\dagger}}_{\uparrow i} 
    \nonumber\\
    &+ \omega_e \sum_{i} b^\dagger_{i} b^{\phantom{\dagger}}_{i}  
    + g \sum_{\sigma i} \left( b^{\phantom{\dagger}}_{i} +  b^\dagger_{i}\right) c^{\dagger}_{\sigma i} c^{\phantom{\dagger}}_{\sigma i},
\end{align}
where $c^{\dagger}$,$c^{\phantom{\dagger}}$ and $b^{\dagger}$, $b^{\phantom{\dagger}}$ are electron and phonon creation and annihilation operators, respectively, $g$ is the electron-phonon coupling and $U$ is the Coulomb repulsion, for simplicity both assumed to be local. For the phonon spectrum we use an Einstein model with dispersionless phonon frequency $\omega_e$.

For the proof of concept, we use a model interaction  of the form 
\begin{equation}
    V(\qvec,\iwm) \rightarrow V(\iwm) = U + g^2 \frac{2 \omega_e}{(\iwm)^2 - \omega_e^2}
\end{equation}
with local Coulomb and electron-phonon interactions.
In order to quantify the strength of the interactions, we define the usual BCS pairing strength $\lambda_{\text{BCS}} = 2 g^2 N_0 / \omega_e$ and the dimensionless Coulomb potential $\mu_C = N_0 U$, with $N_0$ the density of states (DOS) at the Fermi energy.

Even with a local interaction, the momentum dependence of the Green's function causes the numerical complexity of solving for beyond one-loop corrections to be significantly larger than the one-loop theory. 
For simplicity, we therefore make an approximation reminiscent of dynamical mean field theory (DMFT) \cite{georges1996}  by integrating all vertices over their momentum arguments. 
In this way we eliminate the momentum dependencies of the self-energies and vertices. We find the following expressions for the vertices
\begin{align}
    \Gamma(\iwn,\iwnp) \approx& -\frac{1}{\beta} \sum_{n''} V(\iwn-\iwnpp) \nonumber\\
    &\times G^{(0)}(\iwnpp) G^{(0)}(\iwnp-\iwn+\iwnpp) \\
    \chi(\iwn,\iwnp) \approx& \frac{1}{\beta} \sum_{n''} V(\iwnp-\iwnpp) V(\iwn-\iwnpp) \nonumber\\
     &\times G^{(0)}(\iwnp+\iwn-\iwnpp) G^{(0)}(-\iwnpp),
\end{align}
where we defined the local Green's function $G^{(0)}(\iwn) = \sum_{\kvec} G^{(0)}(\kvec,\iwn)$. 
All eigenvectors and kernels are also local in this approximation, such that the corrections to the leading eigenvalue are now given by
\begin{equation}
    \lambda^{(2)}
    \approx \frac{1}{\beta^2} \sum_{n,n'} \phi^{(1L)}_i(\iwn) \hat{K}^{(2)}_{\iwn, \iwnp} \phi^{(1)}_i(\iwnp),
\end{equation}
with corresponding kernels
\begin{widetext}
\begin{align}
    \hat{K}^{(1)}_{\iwn, \iwnp} \approx 
        &- V(\iwn-\iwnp) \sum_\kvec G^{(0)}(\kvec,\iwnp) G^{(0)}(-\kvec,-\iwnp)
        \label{eq:LocalKernelOneLoop}\\
    \hat{K}^{(2\Sigma)}_{\iwn, \iwnp} \approx
        &- V(\iwn-\iwnp) \sum_\kvec G^{(0)}(\kvec,\iwnp) G^{(0)}(-\kvec,-\iwnp) \nonumber\\
        &\times \left( G^{(0)}(-\kvec,-\iwnp) \Sigma^{(1)}(-\iwnp) + \Sigma^{(1)}(\iwnp) G^{(0)}(\kvec,\iwnp) \right) \label{eq:LocalKernelSigma}\\
    \hat{K}^{(2\Gamma)}_{\iwn,\iwnp} \approx
        &- V(\iwn-\iwnp) \sum_\kvec G^{(0)}(\kvec,\iwnp) G^{(0)}(-\kvec,-\iwnp) \left( \Gamma(-\iwn,-\iwnp) + \Gamma(\iwn,\iwnp) \right) \label{eq:LocalKernelGamma}\\
    \hat{K}^{(2\chi)}_{\iwn,\iwnp} \approx
        & \chi(\iwn,\iwnp) \sum_\kvec G^{(0)}(\kvec,\iwnp) G^{(0)}(-\kvec,-\iwnp). \label{eq:LocalKernelChi}
\end{align}
\end{widetext}

\section{Results: Electron-Phonon Coupling}

\begin{figure*}[t!]
    \centering
    \includegraphics[width=0.9\textwidth]{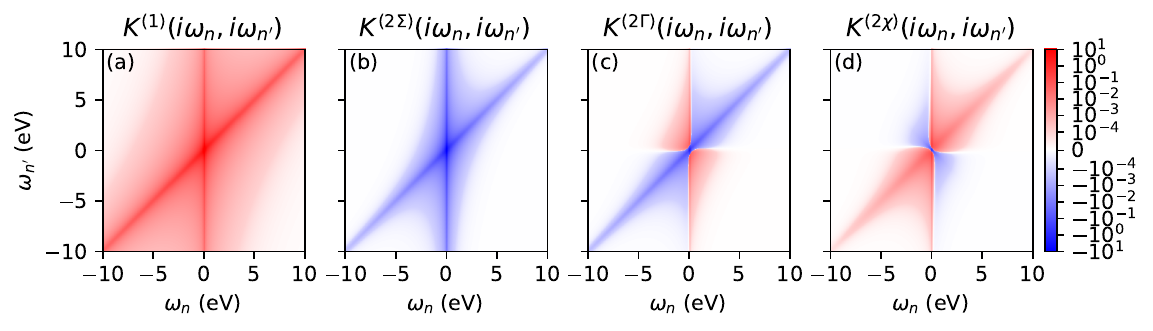}
    \caption{\label{fig:kernels} One-loop (a) and second-order (b-d) contributions to the kernel of the linearized superconducting gap equation. Here $g^2 = 0.5$\,eV$^2$, $\omega_e = 0.3$\,eV, $E_F = 4$\,eV and $U = 0$, such that $\lambda_{\text{BCS}} = 0.88$. The temperature was set to the critical temperature in the corresponding one-loop approximation. Note that the color scale is linear in between $\pm10^{-4}$ and logarithmic elsewhere.
}
\end{figure*}

First, we neglect the Coulomb contributions and investigate the relevance of vertex corrections for 2D superconductivity purely mediated by a local phonon mode (i.e., $U = 0$).
In Fig.~\ref{fig:kernels}(a) we show the corresponding one-loop kernel defined by Eq.~\ref{eq:LocalKernelOneLoop}.
It is positive for all frequencies, reflecting the attractive nature of the phonon mediated electron-electron interaction. 
Analyzing its structure, we note that the peak along $\iwn = \iwnp$ corresponds to the phononic pole of the interaction $V(\iwn-\iwnp)$. The peak along $\iwnp$ at $\iwn = 0$ instead originates from the product of Green's functions. Together, these features render the region of $\pm \omega_e$ around the Fermi energy the dominant region for conventional phonon-mediated pairing.

The exchange correction $K^{(2\Sigma)}$, shown in panel (b), has a negative sign for all frequencies. This reflects the reduction of the critical temperature due to normal-state renormalization \cite{giustino_electron-phonon_2017}, in this case also known as mass-enhancement effects. The frequency structure of $K^{(2\Sigma)}$ is furthermore qualitatively similar to that of $K^{(1)}$, such that one can approximately interpret the exchange correction as a scalar renormalization of the one-loop kernel.
A similar approximation can be derived from the low-energy limit of Eliashberg theory, in which the scalar mass-renormalization factor $Z$ effectively rescales the phonon-induced electron-electron attraction \cite{allen_transition_1975,carbotte_properties_1990}.

The corrections to the kernel from second-order vertex corrections, shown in panels (c) and (d), have a more complicated structure.
Both have sign changes at $\iwn=0$ and at $\iwnp=0$, indicating that there are both repulsive and attractive corrections in different regions of the frequency space.
To make an educated guess about the effects they have to the critical temperature, we may consider only the diagonal $\iwn = \iwnp$. As mentioned before, in the one-loop kernel this diagonal originates from the phononic pole, such that corrections to it can be understood as renormalizations of the interaction strength.
We find that corrections from the three-point vertex $K^{(2\Gamma)}$ (shown in panel (c)) are negative along $\iwn=\iwnp$, such that we may understand it to effectively reduce the one-loop coupling strength and thus reduce the critical temperature. This would be consistent with previous works \cite{grimaldi_nonadiabatic_1995-1,pietronero_nonadiabatic_1995,grimaldi_nonadiabatic_1995,sano_effect_2016}.
Corrections from the four-point vertex $K^{(2\chi)}$ (shown in panel(d)) are not as clear to interpret because of the sign change along $\iwn = \iwnp$. 
For the current parameters, the region of negative sign is relatively small compared to the region of positive sign, such that we expect the four-point vertex to enhance the critical temperature.
We do not expect that tuning the electron-phonon coupling $g^2$ changes this interpretation, since it enters as a scalar prefactor in the expression for $K^{(2\chi)}$.
However, tuning the phonon frequency $\omega_e$ or the Fermi energy $E_F$ has a less trivial effect on the kernel, such that this could affect the sign of the corrections to $T_c$ from the four-point vertex.\\

\begin{figure}[t!]
    \centering
    \includegraphics[width=0.99\linewidth]{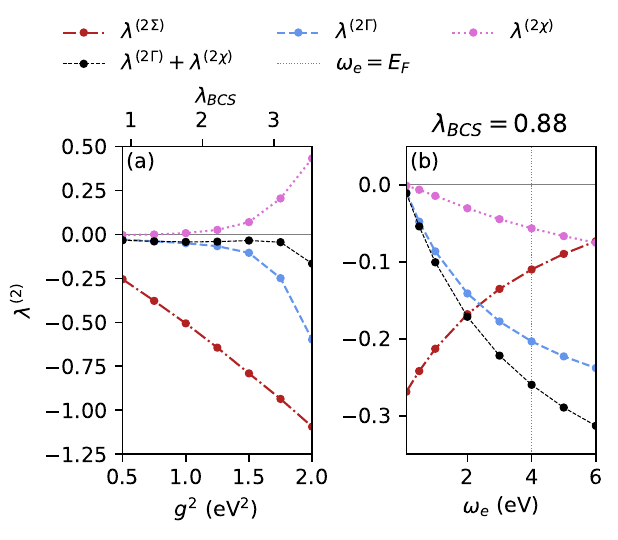}
    \caption{\label{fig:eigenvalues} Second-order corrections $\lambda^{(2)}$ to the leading eigenvalue of the linearized one-loop gap equation. In all cases, the temperature was fixed to the critical temperature in the corresponding one-loop approximation, such that $\lambda^{(1)} = 1$ for all parameters. Here we start from the parameters $g^2 = 0.5$\,eV$^2$, $\omega_e = 0.3$\,eV, $E_F = 4$\,eV and $U = 0$, and from there vary $g^2$ in panel (a) and vary $\omega_e$ and $g^2$ such that $\lambda_{\text{BCS}}$ is fixed in panel (b). The dotted vertical line in panel (b) indicates where $\omega_e = E_F$.
}
\end{figure}

In Fig.~\ref{fig:eigenvalues} we show the various second-order corrections $\lambda^{(2)}$ to the leading eigenvalue of the linearized one-loop gap equation $\lambda^{(1)}$. In all cases, the temperature was tuned such that $\lambda^{(1)} = 1$.
In panel (a) we tune the effective coupling strength $\lambda_{\text{BCS}}$ by varying $g^2$, while fixing $\omega_e = 0.3$\,eV and $E_F = 4$\,eV. The exchange correction $\lambda^{(2\Sigma)}$ is negative, again reflecting the reduction of $T_c$ due to normal-state renormalization.
The signs of the vertex corrections $\lambda^{(2\Gamma)}$ and $\lambda^{(2\chi)}$ are opposite, as predicted from the analysis of the kernels. Interestingly, however, they also have similar magnitude, such that the total vertex corrections $\lambda^{(2\Gamma)} + \lambda^{(2\chi)}$ (black dashed line) has a magnitude less than 0.05 up to $g^2 \approx 1.7$\,eV$^2$.
Since in all cases $\omega_e / E_F \ll 1$, these findings are in agreement with Migdal's theorem.

To further test the validity of Migdal's theorem in 2D, we vary in panel (b) the phonon frequency $\omega_e$ at fixed $\lambda_{\text{BCS}}$. 
We find that $\lambda^{(2\Gamma)}$ is negative for all $\omega_e$. For $\omega_e < E_F$ it furthermore approximately behaves as $\lambda^{(2\Gamma)} \propto -\sqrt{\omega_e / E_F}$, which agrees well with analytical results~\cite{madhukar_coupled_1977}.
The corrections from the four-point vertex term $\lambda^{(2\chi)}$ also become negative and follow a similar trend as $\lambda^{(2\Gamma)}$, but with a smaller magnitude. 
Since both vertex corrections are negative, we do not get the cancellation effect we observed at $\omega_e = 0.3$\,eV. 
The total magnitude of vertex corrections therefore increases as $\omega_e$ is tuned closer to $E_F$, as predicted by Migdal's theorem. Based on the sign of the corrections to the leading eigenvalue, we furthermore predict that neglecting vertex corrections will lead to an overestimation of the critical temperature in the regime of large $\omega_e$.

\section{Results: Local Coulomb Interactions}

\begin{figure*}[t!]
    \centering
    \includegraphics[width=0.9\textwidth]{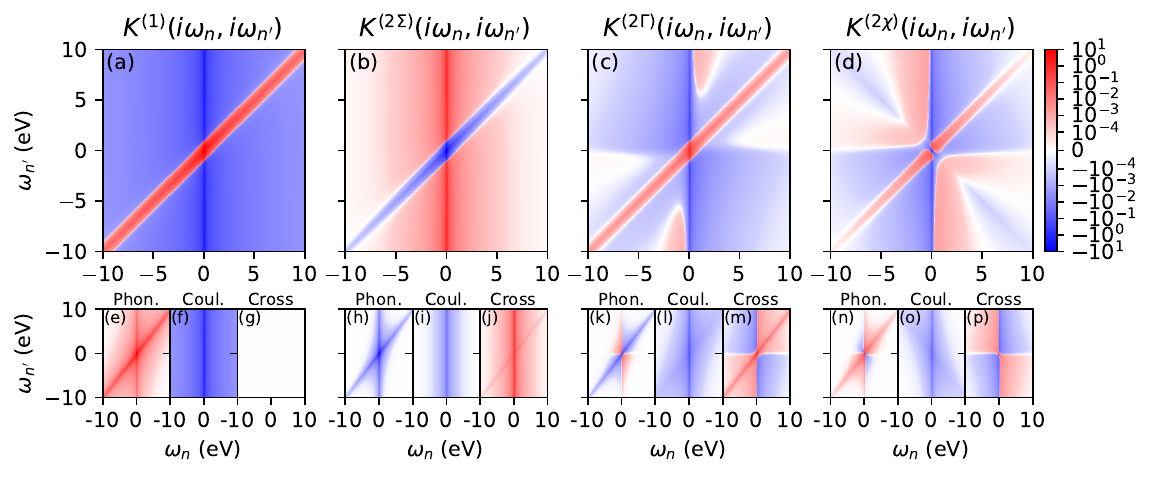}
    \caption{\label{fig:kernelsWithU}
    One-loop (a) and second-order (b-d) contributions to the kernel of the linearized superconducting gap equation, when including both electron-phonon coupling and a local Coulomb repulsion term.
    (e-p) The phononic (Phon.), Coulombic (Coul.) and cross-term (Cross) contributions to the respective kernels above.
    Here $g^2 = 0.5$\,eV$^2$, $\omega_e = 0.3$\,eV, $E_F = 4$\,eV and $U = 0.3$\,eV, such that $\lambda_{\text{BCS}} = 0.88$ and $\mu_C = 0.08$.
    In all plots the temperature was fixed to $T = 77$\,K, which is the critical temperature at $U=0$ in the one-loop approximation. Note that the color scale is linear in between $\pm10^{-4}$ and logarithmic elsewhere.
}
\end{figure*}

In Fig.~\ref{fig:kernelsWithU} we show the one-loop and beyond one-loop kernels when we include a local Coulomb interaction $U = 0.3$\,eV on top of the electron-phonon interaction discussed in the previous section.
Since the second-order kernels depend quadratically on the interaction strength $V$, we can expand them into terms which are quadratic in the electron-phonon and Coulomb interactions, as well as a cross-term which mixes them. 
In panels (e-p) of Fig.~\ref{fig:kernelsWithU} we show these various contributions to the kernels.

The one-loop kernel depends linearly on the interaction $V$. Inclusion of a local Coulomb interaction therefore simply reduces the intensity of the kernel by the $\iwn$-independent term $-U \sum_{\kvec} G^{(0)}(\kvec,\iwnp) G^{(0)}(-\kvec,-\iwnp)$, shown in panel (f). As a consequence, the full kernel (panel (a)) has an attractive low-frequency region along the diagonal, and a repulsive high-frequency tail for $\omega_n \rightarrow \infty$.
This structure yields the typical sign-change in the anomalous self-energy when the Coulomb interaction is treated as a scalar pseudo-potential in Eliashberg theory \cite{coleman_introduction_2015,morel_calculation_1962}. Note that since this is a first order term, there is no cross-term contribution (panel (g)).

Similar to the $U=0$ case, the exchange corrected kernel $K^{(2\Sigma)}$ has a similar structure to the one-loop kernel, but with opposite sign (panel (b)).
Therefore, it still effectively reduces the phonon induced attraction along the diagonal. 
Interestingly, however, it now has an attractive high-frequency limit, which may counteract the $T_c$ reduction from mass-renormalization observed at $U=0$.
We find that this attractive part originates entirely from the positive cross-term contribution (panel (j)), and not from the individual phononic or Coulombic terms, which are both negative (panels (h) and (i)). This shows that there is a non-trivial interplay between the electron-phonon and Coulomb interactions already without vertex corrections, which may be advantageous for superconductivity.

The structure of the vertex-correction kernels $K^{(2\Gamma)}$ and $K^{(2\chi)}$ is significantly altered by including Coulomb repulsion.
For $K^{(2\Gamma)}$ (panel (c)), the diagonal is now positive, whereas it was negative at $U=0$. This indicates that vertex corrections from the three-point vertex might switch from repulsive to attractive as the value of $U$ is increased. Similar to the $K^{(2\Sigma)}$ kernel, this additional attractive part originates entirely from the cross-term contribution (panel (m)), which indicates that the three-point vertex corrections can be advantageous for superconductivity only if both electron-phonon and Coulomb interactions are active at the same time.

The diagonal of the kernel $K^{(2\chi)}$ (panel (d)) has a qualitatively similar structure as the corresponding kernel at $U=0$, such that we hypothesize it to still reduce the critical temperature upon the inclusion of non-zero $U$.
This hypothesis is further supported by the completely negative Coulomb contribution (panel (o)) as well as the negative diagonal of the cross-term contribution (panel (p)).
However, for both $K^{(2\Gamma)}$ and $K^{(2\chi)}$, the high-frequency limit is drastically altered upon the inclusion of Coulomb repulsion. It has alternating attractive and repulsive regions, which might have hard-to-predict consequences for the critical temperature. 
In both cases the cross-term has a large contribution to the non-trivial high-frequency structure, which shows that a careful and consistent treatment of both electron-phonon and electron-electron interactions is required for a proper description of vertex corrections in layered superconductors.
We also note that the Coulomb contributions on their own are completely negative (panels (l) and (o)). This is in agreement with a recent work for the uniform electron gas~\cite{cai_superconductivity_2026}, where the authors found an enhanced Tolmachev-Morel-Anderson (TMA) Coulomb pseudo-potential $\mu^*$ due to vertex corrections to the screened electron-electron interaction.\\

\begin{figure}[t!]
    \centering
    \includegraphics[width=0.99\linewidth]{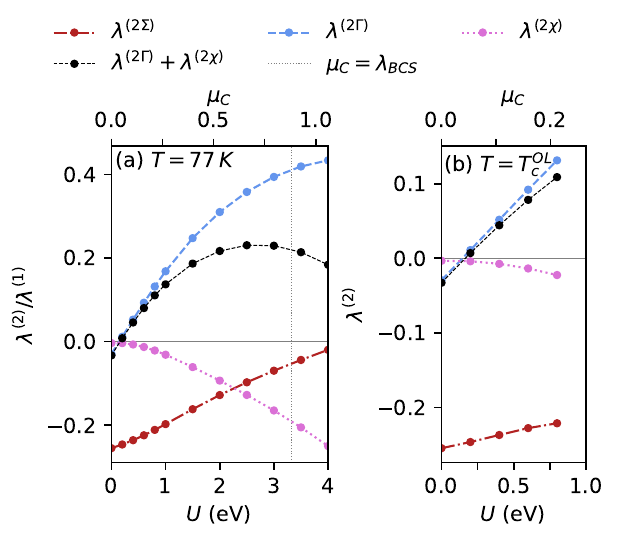}
    \caption{\label{fig:eigenvaluesWithU}
    Second-order corrections $\lambda^{(2)}$ to the leading eigenvalue of the linearized one-loop gap equation as a function of $U$. Here $g^2 = 0.5$\,eV$^2$, $\omega_e = 0.3$\,eV and $E_F = 4$\,eV, such that $\lambda_{\text{BCS}} = 0.88$. In (a) the temperature was fixed to $T = 77$\,K, which is the critical temperature at $U=0$ in the one-loop approximation. To account for $\lambda^{(1)}$ not being unity at $U>0$, we plot on the vertical axis $\lambda^{(2)} / \lambda^{(1)}$. In (b) the temperature was fixed to the critical temperature in the corresponding one-loop approximation, such that $\lambda^{(1)} = 1$ for all $U$.
}
\end{figure}

In Fig.~\ref{fig:eigenvaluesWithU} we show the effect of the local Coulomb repulsion $U$ on the corrections to the leading eigenvalue. 
Due to unfeasibly high computational costs at low temperatures, we performed these calculations at the one-loop critical temperature $T^{\text{OL}}_c$ only for $U < 1$\,eV (panel (b)). To also obtain data at larger $U$, we performed additional calculations at fixed temperature $T = 77$\,K (panel (a)). In this case $\lambda^{(1)}$ changes as we vary $U$, which we account for by plotting $\lambda^{(2)} / \lambda^{(1)}$ instead of $\lambda^{(2)}$ directly. These results agree well with the results at $T=T^{\text{OL}}_c$ in the regime $U<1$\,eV, such that we can approximate $\lambda^{(2)}(T^{\text{OL}}_c) \approx \lambda^{(2)}(T) / \lambda^{(1)}(T)$ for some $T > T^{\text{OL}}_c$.
We use phonon-properties $g^2 = 0.5$\,eV$^2$ and $\omega_e = 0.3$\,eV (i.e., $\lambda_{\text{BCS}} = 0.88$), for which we have shown in the previous section that vertex corrections are negligible when $U = 0$.

Let us first focus on the regime $U \ll \lambda_{\text{BCS}} / N_0$ (i.e., left of the gray dotted line in Fig.~\ref{fig:eigenvaluesWithU}(a)). 
Here, the one-loop critical temperature is suppressed by enhanced Coulomb repulsion $U$, as predicted by conventional Eliashberg theory \cite{morel_calculation_1962,tolmachev_logarithmic_1961,mcmillan_transition_1968,dynes_mcmillans_1972,allen_transition_1975}.
Interestingly, the contribution from the exchange normal state renormalization $\lambda^{(2\Sigma)}$ (red line) increases with $U$, thus counteracting the suppression of the critical temperature. This is a consequence of the interplay between the electron-phonon and Coulomb interactions, as reflected by the attractive high-frequency limit of the corresponding kernel $K^{(2\Sigma)}$.

The correction from the three-point vertex $\lambda^{(2\Gamma)}$ (blue line) also increases in this regime. While corrections from the four-point vertex $\lambda^{(2\chi)}$ (pink line) partially counteract those of $\lambda^{(2\Gamma)}$, the sum of the vertex corrections (black dashed line) nonetheless rapidly becomes significant as $U$ is increased from 0. Since the sign of the total vertex correction is mostly positive in this regime, neglecting them will lead to an underestimation of the critical temperature. 
In the regime $U \approx \lambda_{\text{BCS}} / N_0$ (i.e., around the gray dotted line) the strength of the Coulomb repulsion is similar to the phonon induced electron-electron attraction for all frequencies. 
We find that the four-point vertex contribution $\lambda^{(2\chi)}$ gets a magnitude larger than the three-point vertex contribution $\lambda^{(2\Gamma)}$, such that the total vertex correction (black dashed line) has a maximum.
Overall, the magnitude of the vertex corrections are large compared to the one-loop leading eigenvalue in this regime, such that we expect one-loop theories as well as our perturbative formalism to break down here.
This is in agreement with the fact that $U$ has a similar order of magnitude as the bandwidth $W = 4t = 6$\,eV in this regime, such that strong correlation effects on the DMFT level are expected to play a role.

\begin{figure*}[t!]
    \centering
    \includegraphics[width=0.99\linewidth]{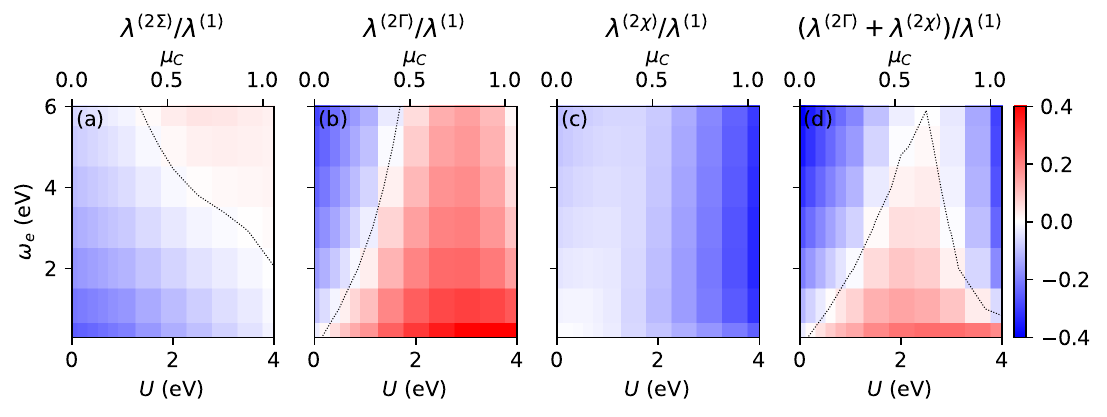}
    \caption{\label{fig:eigenvaluesColorplot}
    Second-order corrections $\lambda^{(2)}$ to the leading eigenvalue of the linearized one-loop gap equation as a function of $U$ and $\omega_e$. The black dotted line traces the region where the corresponding correction vanishes. We fix $\lambda_{\text{BCS}} = 0.88$ and $E_F = 4$\,eV. In all cases the temperature is fixed to the one-loop critical temperature at $U=0$ and $\omega_e = 0.3$\,eV. To account for $\lambda^{(1)}$ not being unity, we plot on the color scale $\lambda^{(2)} / \lambda^{(1)}$.
}
\end{figure*}

To further study the interplay of the Coulomb and electron-phonon interactions, we show in Fig.~\ref{fig:eigenvaluesColorplot} color maps of the various second-order eigenvalue corrections as a function of both $U$ and $\omega_e$. The exchange contribution $\lambda^{(2\Sigma)}$ (panel (a)) is maximally negative when both $U$ and $\omega_e$ are small, but becomes positive as both $U$ and $\omega_e$ increase.
As found before, the three-point vertex correction (panel (b)) increases as $\omega_e$ is enhanced and reduces as $U$ is enhanced. This combination leads to a line (black dotted) along which $\lambda^{(2\Gamma)}$ changes sign. The four-point vertex correction (panel (c)) is negative for all parameters considered here, which partially cancels the positive $\lambda^{(2\Gamma)}$ at large $U$. As a consequence, the total vertex correction (panel (d)) can be zero even when both $\omega_e$ and $U$ are significant. In these regimes the one-loop theory may be seen as a valid approximation due to potential system-specific cancellations between the different vertex correction channels, even though Migdal's theorem is violated.

\section{Conclusions \& Outlook}

In conclusion, we have proposed a formalism for quantifying the importance of vertex corrections beyond one-loop theories in superconducting systems. The formalism is based on a perturbative expansion of the leading eigenvalue of the linearized superconducting gap equation.
For a 2D nearest-neighbor tight-binding model on a square lattice without Coulomb interactions, we have shown that vertex corrections are small as long as $\omega_e / E_F \ll 1$ and the coupling strength $\lambda_{\text{BCS}}$ is not too large, in agreement with Refs.~\cite{esterlis_breakdown_2018,schrodi_full-bandwidth_2020}. At larger coupling strengths of $\lambda_{\text{BCS}} \gtrsim 2.5$, the corrections from the three- and four-point vertices both become significant, but opposite in sign, such that the total vertex corrections to the one-loop leading eigenvalue are less than 5 percent up to $\lambda_{\text{BCS}} \approx 3$.
The inclusion of a local Coulomb term $U$ in the interaction introduces non-trivial structure in the beyond one-loop kernels, which results in additional positive contributions to the leading eigenvalue from vertex corrections as long as the Coulomb interaction is smaller than the bosonic coupling strength.

Our results suggest that the one-loop theory for superconductivity is justified for conventional 2D electron-phonon mediated superconductors as long as $\omega_e / E_F \ll 1$ and coupling strengths $\lambda_{\text{BCS}} \lesssim 3$.
Upon the inclusion of a local Coulomb potential, neglecting vertex corrections will lead to an underestimation of the critical temperature for $\mu_C < \lambda_{\text{BCS}}$. 
Therefore, if ab-initio Eliashberg theory, using a first-principles TMA pseudopotential $\mu^*$, underestimates the experimental $T_c$, we take this as an indication that vertex corrections are not negligible.
Alternatively, if $\mu^*$ is instead treated as a phenomenological fitting parameter, we expect it to be small compared to the $\mu^*$ extracted from RPA calculations when vertex corrections are relevant.

The formalism we proposed is not limited to local interactions.  A  natural extension of this work is to investigate the effect of non-locality in the interaction $V$ on vertex corrections in 2D.
However, the $\mathcal{O}(N_k^3)$ scaling of the vertex functions with the momentum mesh size $N_k$ quickly makes non-local computations unfeasibly expensive when using the simple linearly discretized meshes employed here.
More sophisticated methods for evaluating momentum sums, including methods based on tensor networks \cite{nunez_fernandez_learning_2022} or adaptive Brillouin zone integration methods \cite{kaye_automatic_2023,van_munoz_autobzjl_2024}, could be used instead.
In this way, our formalism could be used to explore the effect of bosons with momentum dependent dispersions on vertex corrections, thereby enabling also the investigation of beyond-RPA corrections to the interaction itself. 
This is particularly relevant for the study of plasmon-mediated superconductivity in layered materials, as the 2D plasmon mode is dispersive and predicted to significantly affect superconductivity~\cite{pashitskii_plasmon_2008,bill_electronic_2003,takada_plasmon_1978, takada_plasmon_1992,akashi_density_2014,akashi_development_2013,in_t_veld_screening_2023,in_t_veld_enhancing_2026}. In previous works we have used a one-loop theory to show that plasmons can enhance the critical temperature in low-screening environments~\cite{in_t_veld_screening_2023,in_t_veld_enhancing_2026}. From the current work we hypothesize that this enhancement may be even stronger when vertex corrections are taken into account, but a consistent treatment of the non-local interaction is needed for definitive conclusions.
Finally, a non-local extension of our formalism may be used to study vertex corrections in superconductors whose gap-function has unconventional symmetry, such as p- or d-wave symmetry.

\section{Computational Details}
The model described in this work was implemented using the TRIQS \cite{parcollet_triqs_2015} and TPRF \cite{nils_wentzell_triqstprf_2024} codebase.
All momentum sums were performed on linearly discretized meshes with 2000x2000 points. 
All kernels were evaluated on linearly discretized Matsubara meshes, with a high-frequency cutoff at $\omega_c = 30$\,eV.

\section{Acknowledgments}
YV acknowledges funding by the Cluster of Excellence ‘CUI: Advanced Imaging of Matter’ of the Deutsche Forschungsgemeinschaft (DFG) (EXC 2056, Project ID 390715994). 
MIK acknowledges support from the Wallenberg Initiative Materials Science for Sustainability (WISE) funded by the Knut and Alice Wallenberg Foundation (KAW) and from Synergy Grant by the European Research Council (854843-FASTCORR). 
M.R. acknowledges support from the Vidi ENW research programme of the Dutch Research Council (NWO) [Grant DOI: 10.61686/YDRHT18202] with File No. VI.Vidi.233.077.
AJM was supported in part  by the National Science Foundation through the Columbia University Materials Research Science and Engineering Center (MRSEC) under NSF Award No. DMR-2614607.
The Flatiron Institute is a division of the Simons Foundation.

\clearpage
\bibliography{bib}

\end{document}